\documentclass[aps,prd,floatfix,twocolumn,altaffilletter,superscriptaddress,preprintnumbers,tightenlines,showpacs,showkeys,nofootinbib,notoccite]{revtex4-2}
\usepackage[utf8]{inputenc}
\usepackage[colorlinks=true,citecolor=blue,linkcolor=blue]{hyperref}
\usepackage[normalem]{ulem}
\usepackage{amsmath,amssymb, mathrsfs,esvect,amsfonts}
\usepackage{epsfig}
\usepackage{graphicx}               
\usepackage{url}
\usepackage{physics}
\usepackage{color}
\usepackage{slashed}
\usepackage{multirow}
\usepackage{placeins}
\usepackage[dvipsnames]{xcolor}
\usepackage{epstopdf}
\usepackage{soul}
\usepackage{tikz}
\usepackage[capitalise, english]{cleveref}
\usepackage{siunitx}
\usepackage{xspace}
\usepackage{booktabs}
\usepackage{subcaption}
\usepackage[capitalise]{cleveref}
\usetikzlibrary{trees}
\usetikzlibrary{decorations.pathmorphing}
\usetikzlibrary{decorations.markings}

\newcommand\myshade{80}
\colorlet{mylinkcolor}{ForestGreen}
\colorlet{mycitecolor}{Red}
\colorlet{myurlcolor}{violet}

\hypersetup{
	linkcolor  = mylinkcolor!\myshade!black,
	citecolor  = mycitecolor!\myshade!black,
	urlcolor   = myurlcolor!\myshade!black,
	colorlinks = true
}

\definecolor{jblue}{RGB}{20,50,100}
\definecolor{npurple}{RGB} {153, 51, 204}
\definecolor{wred}{RGB}{217,0,56}
\definecolor{white}{RGB}{255,255,255}
\definecolor{forestgreen}{HTML}{228B22}

\allowdisplaybreaks
\usepackage{tikz,xcolor,hyperref}

\definecolor{lime}{HTML}{A6CE39}
\DeclareRobustCommand{\orcidicon}{\hspace{-1mm}
	\begin{tikzpicture}
		\draw[lime, fill=lime] (0,0) 
		circle [radius=0.16] 
		node[white] {{\fontfamily{qag}\selectfont \tiny \,ID}};
		\draw[white, fill=white] (-0.0525,0.095) 
		circle [radius=0.007];
	\end{tikzpicture}
	\hspace{-3mm}
}

\foreach \x in {A, ..., Z}{\expandafter\xdef\csname orcid\x\endcsname{\noexpand\href{https://orcid.org/\csname orcidauthor\x\endcsname}
		{\noexpand\orcidicon}}
}

\usepackage{tikz}
\usepackage{tikz-feynman}
\tikzfeynmanset{compat=1.0.0}

\begin{document}
\title{
Freeze-in Dark Matter as Late-Time Heat Engine for Neutron Stars
}
	
	\author{Maxim Pospelov}
	\email{pospelov@umn.edu}
		\affiliation{William I. Fine Theoretical Physics Institute, School of Physics and Astronomy\\ University of Minnesota, Minneapolis, MN 55455, USA}
	\affiliation{School of Physics and Astronomy, University of Minnesota, Minneapolis, MN 55455, USA}
	\author{Samya Roychowdhury}
	\email{roych027@umn.edu}
	\affiliation{School of Physics and Astronomy, University of Minnesota, Minneapolis, MN 55455, USA}
\date{\today}
	
\begin{abstract}
Present-day neutron stars (NS) can contain an abundant but extremely weakly-coupled population of $\sim {\cal O}(1-100)\,{\rm MeV}$ dark matter (DM) particles $\chi$ produced in the same core-collapse supernova event that gave birth to a NS. 
Building on our previous work, we analyze the case of freeze-in dark matter connected to the Standard Model via a massive dark photon. The effective coupling constant that regulates dark matter abundance is very small, {\em e.g.} $\alpha_{\rm FI} \sim \mathcal{O}(10^{-26})$,  
but even that range can be probed by the late-time annihilation of DM and resulting energy injection that raises the observable NS temperature. The production of DM is enhanced when $m_{V}$ is close to the plasma frequency ($\sim 20\, \rm MeV$), in which case the $\mathcal{O}(10^{-3})$ number of $\chi$ particles per baryon can be produced. 
Using the observational limit on PSR J2144-3933, we derive new constraint on dark photon and dark matter parameter space beyond the reach of other probes, including direct and indirect detection, laboratory beam dumps and supernovae energy loss to DM.
\end{abstract}
\maketitle
\section{Introduction}
The existence of nonbaryonic dark matter (DM) has been confirmed by a number of cosmological and astrophysical observations, including gravitational lensing, galactic and cluster dynamics, and the cosmic microwave background. According to the Planck 2018 analysis \cite{Planck2018}, DM constitutes around $26.8\%$ of the energy budget of the universe. However, none of the established particles from the Standard Model (SM) can account for the DM component. Identifying the microscopic nature of DM, therefore, motivates the extension of SM. Several mechanisms have been proposed to match the observed DM abundance. In this work, we focus on the class of models in which DM is produced via the so-called ``freeze-in" (FI) mechanism \cite{Hall:2009bx,Dodelson:1993je,McDonald:2001vt}. We extend our previous work \cite{pospelov2026} on FI dark matter in neutron stars causing late-time heat injection to an important subclass of DM models mediated by the so-called dark photons \cite{Holdom:1985ag,Brahm:1989iy,Fayet:2007ua,Pospelov:2007mp,Arkani-Hamed:2008hhe}.

The freeze-in mechanism assumes that the initial DM abundance is negligible. Dark matter is produced through rare decays or scattering processes involving particles in the thermal SM bath. The feeble interaction between the two sectors, however, prevents DM from attaining chemical equilibrium with the SM plasma. As the Universe expands and cools, the DM yield gradually increases until the relevant production processes become inefficient (either because the temperature falls below the kinematic threshold for DM production or because the abundance of a massive parent particle becomes Boltzmann suppressed), leaving a frozen-in abundance, while the interaction rate remains below the Hubble expansion rate throughout.

Despite the feeble interactions involved, several possibilities for testing freeze-in DM have been investigated. These include direct-detection searches in vector-mediated scenarios \cite{Hambye:2018dpi,Barman:2024,DAMIC-M:2025luv}, as well as displaced or long-lived particle signatures when DM is produced by decaying of a heavier parent state \cite{Co2015,No2020}. In particular, DAMIC-M experiment recently excluded the benchmark model for ultralight-dark-photon freeze-in scenario in the range  \(3.5~\mathrm{MeV}\lesssim m_\chi\lesssim490~\mathrm{MeV}\) at \(90\%\) confidence level \cite{DAMIC-M:2025luv}. These limits are model dependent, particularly through the mediator properties and production channel. Astrophysical observations of core-collapse supernovae (SN) and neutron stars (NS) contrasted with theoretically derived modifications caused by DM, therefore, can provide an important complementary tool.

 During core collapse SN and the subsequent proto-neutron star (PNS) phase, the hot and dense stellar medium can efficiently produce feebly interacting particles. Hence, the duration and energetics of the neutrino burst observed from SN1987A can place strong restrictions on any additional particles that escape and accelerate the cooling of the proto-neutron star. These restrictions are commonly formulated through the so-called Raffelt criterion corresponding to an exotic luminosity below a few$\times10^{52}\ {\rm erg \ s^{-1}}$ \cite{Raffelt:1996wa, Dreiner2014}. This energy-loss argument has been applied extensively to axions, dark photons, light mediators, millicharged particles, and sub-GeV dark matter (see {\em e.g.} Refs. \cite{Kazanas:2014mca,Rrapaj:2016,Hardy:2017,Chang:2018,DeRocco:2019njg} for a subset of papers relevant for dark photons and light dark matter through a dark photon portal). The resulting bound depends on the particle transport regime, whether it is free streaming, diffusing, decaying, or undergoing reabsorption. Dark-sector self-interactions can additionally lead to self-trapping \cite{DeRocco:2019,Sung:2021}. 

As the PNS cools and evolves into a mature NS, its temperature decreases dramatically, but its large density, strong gravitational field, and highly degenerate interior can make NS an exceptional probe of dark matter. Halo dark matter passing through the star can be gravitationally accelerated to relativistic velocities and, after losing sufficient energy through scattering, gets captured and thermalized within the stellar medium \cite{Goldman:1989,Kouvaris:2010,Bertoni:2013}. DM captured by a NS deposits kinetic energy during scattering, while an annihilating population may provide an additional heating contribution through the release of its rest mass energy \cite{Baryakhtar:2017,Raj:2018,Joglekar:2020}. Non-annihilating DM may instead accumulate, become self-gravitating, and potentially modify the stellar structure or induce gravitational collapse \cite{McDermott:2012,Bell:2013}. Modern calculations include general-relativistic kinematics, Pauli blocking, nucleon structure, and realistic equations of state \cite{Bell:2020,Bell:2021,Alvarez:2023,BramanteRaj:2024}. The framework has also been extended to leptonic targets, inelastic scattering, and other nonstandard interactions \cite{Bell:2025,Davoudiasl:2026,Liu:2026}. It has to be said, however, that even 100\% efficient trapping mechanism followed up by the complete absorption of trapped DM energy including its rest mass, at the present time {\em cannot} be probed by the heating of the old NS. A significant (more than four orders of magnitude) progress in detecting/constraining old NS luminosities is required before any conclusions can be drawn about the capture of weakly interacting massive particle DM from {\em outside}. 

\begin{figure}[t]
\includegraphics[width=0.36\textwidth]{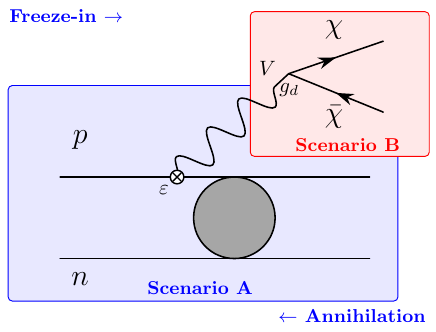}
\caption{Feynman diagram for the production of DM pairs. The
annihilation occurs through the reverse process via an off-shell
mediator. The two freeze-in production scenarios are shown. For
scenario A, $\alpha_{\rm FI}=\varepsilon^{2}e^{2}/(4\pi)$, while for
scenario B, $\alpha_{\rm FI}=g_d^{2}/(4\pi)$}
\label{fig:F_diagrams}
\end{figure}
Pioneering use of exotic physics as a late-time NS heat engine was proposed more than twenty years ago in Ref.\,\cite{Hannestad:2003yd}. The original idea combined early PNS production with late-time heating through decays. In our previous work, we showed that even for extremely small couplings, the FI DM (mass range from a few MeV to 100 MeV) produced during SN phase and eventually getting retained because of strong gravitational field of NS may exceed the amount of DM captured from halo by many orders of magnitude \cite{pospelov2026}. These retained exotic particles, if stable, can build up a DM population that could survive on astronomical timescales. The retained population of DM can convert back to SM during NS cooling, giving late heating signature of cold NS. It is clear that the retention on the astronomical time scale implies that the rate of the reverse process is slow compared with the production, $\Gamma_{\rm SM \to DM} \gg \Gamma_{\rm DM \to SM}$, which can happen for a significant portion of the parameter space for FI models \cite{pospelov2026}. 
As an example, we considered a lepton-force mediated FI DM model, produced via neutrino fusion, and were able to derive unique constraints on parameter space effectively probing scattering cross-section with SM $\sigma_{\chi e} \propto 10^{-70}\, \rm cm^2$.  

In the present work, we continue our study of FI DM in NS setting by exploring a dark photon portal realization, which is conceptually similar but introduces additional technical complications. While the leptonic force model employed two-step production, $\nu_{\mu(\tau)}\bar\nu_{\mu(\tau)} \to V;~ V\to \chi\bar \chi$, both in the early Universe and in the SN stage, the significant particle-antiparticle asymmetry of stars changes the mechanism for the dark-photon-mediated model: 
\begin{eqnarray}
e^+e^- \rightarrow V,\qquad V\rightarrow\chi\bar{\chi}~~~{\rm early\,Universe}
\\
    n+p\rightarrow n+p+V,\qquad V\rightarrow\chi\bar{\chi}~~~{\rm SN\,production}
\end{eqnarray}
Due to extremely suppressed positron numbers in stars and strong Pauli blocking of electrons, the mediator is instead produced directly through neutron-proton bremsstrahlung and subsequently decays into a pair of DM particles ($\chi$ and $\bar\chi$).

Neutron-proton bremsstrahlung has been established as a dominant production mechanism for light vector mediators in the central PNS environment \cite{Rrapaj:2016,Chang:2017,Hardy:2017,Chang:2018}. Note that although proton-proton bremsstrahlung is also a possibility, it occurs at quadrupole (or charge radius $E0$) order. On the other hand neutron-proton bremsstrahlung happens via an electric dipole transition and hence its contribution is dominant for production of DM \cite{Rrapaj:2016}.

As argued in the Ref.\,\cite{pospelov2026}, the total number of DM produced during PNS phase is not a useful quantity since most of $\chi$ and $\bar\chi$ will be energetic enough to escape the gravitational pull of the star. Hence, we have proceeded to evaluate how many of the produced DM is actually retained. Depending on chosen parameters, these retained DM particles may not have enough kinetic energy to produce $V$ on-shell (i.e. $\chi\bar\chi \rightarrow V$) during annihilation. Instead, the annihilation has to proceed through an off-shell intermediate $V^*$, and is naturally much delayed. For the annihilation process, we have studied two possibilities: the inverse neutron-proton bremsstrahlung process and annihilation via pion production. These annihilation processes should give rise to late heating signatures in cold NS. In the end, we have utilized the observational constraint on abnormal energy sources of the coldest NS/pulsar PSR J2144-3933 (with $kT \lesssim 3\, \rm eV$) \cite{Guillot:2019ugf} to derive novel constraints on the relevant parameter space.  

Subsequent sections contain the description of the model and treatment of the production mechanisms (Section II), annihilation mechanisms (Section III), and the resulting constraints on DM model parameter space (Section IV). We reach our conclusions in Section V that also raises some discussion issues. 

\section{FI DM Model and Production}
Our model contains stable DM, the cosmological abundance of which was built via freeze-in. The full Lagrangian under consideration has two extra parts other than the SM Lagrangian- gauged dark sector and portal interaction between two sectors.
\begin{eqnarray}
{\cal L} &=&  {\cal L}_{\rm SM} + {\cal L}_{\rm dark} + {\cal L}_{\rm portal} ,\\
 {\cal L}_{\rm dark} &=& \bar \chi (\gamma_\alpha (i \partial_\alpha + g_d V_\alpha)-m_\chi)\chi \nonumber \\&-& \frac14(V_{\mu\nu})^2 +\frac{m_V^2}{2}V_\mu^2 \\
 {\cal L}_{\rm portal}&=& \varepsilon \frac12 F_{\mu\nu}V_{\mu\nu}
\end{eqnarray}
In this model, an off-shell SM photon (field strength $F_{\mu\nu}$) can mix with a massive dark dark vector $V$ (field strength $V_{\mu\nu}$) with $\varepsilon$ being the mixing parameter\footnote{An equivalent notation for dark photon often uses $A'_\mu$.}. 
Due to extreme smallness $\varepsilon$ can always be treated perturbatively, and in the lowest order. 
Together, the new states we are considering are the DM particles $\chi$ and $\bar\chi$ and the vector boson $V_\mu$. The entire parameter space will be given by $\{m_\chi,m_V,g_d,\varepsilon\}$. 
This is a very common set of parameters, actively discussed in the dark-photon-portal DM literature \cite{Batell:2009di,Izaguirre:2015yja,Berlin:2020uwy}. Finally, the spin of dark matter particles, which is an extra assumption, is taken here to be 1/2. The analysis of bosonic cases is also interesting but requires dedicated investigations. 

For the NS application that we are about to study, particle masses are taken to be in the range of few MeV to 100s of MeV. All the couplings are also assumed to be small enough and outside the range probed by direct detection. In addition, throughout this article, we have assumed $m_\chi < m_V$ and $m_V= 3m_\chi$. The particular choice of the ratio $m_V$ to $m_\chi$ is widely used in the literature (see {\em e.g.} \cite{Berlin:2020uwy}), but is not a crucial assumption. We remark at this point that $m_V\gg m_\chi$ will strongly suppress the trapped abundance of DM particles, while $m_\chi\gg m_V$ may lead to relatively fast ``depopulation" of stored DM and possibly new cooling channels if $m_V$ is very small. Investigating the full range of $m_V/m_\chi$ falls outside the range of this work. 

As stated earlier, the production of DM particles happen via on-shell production of $V$, followed by decay to $\chi \bar\chi$. Similar to Ref. \cite{pospelov2026}, two freeze-in scenarios can be modeled for DM production, depending on the relative coupling strengths. We will distinguish two leading scenarios, depending where smallest coupling parameter is assumed to be $\varepsilon$ or $g_d$:
\begin{itemize}
    \item \underline{\textbf{Scenario A}}: The $\varepsilon$ parameter is very small. Hence, the freeze-in mechanism is production of $V$ from SM bath $(e^+ e^- \rightarrow V)$. The other parameter $g_d$ is large enough comparable to $\varepsilon$, ensuring the decay $V \rightarrow \chi \bar\chi$ is fast.
    \item \underline{\textbf{Scenario B}}: The $\varepsilon$ is large enough that it allows thermalization of $V$. That means, the out of equilibrium decay $V \rightarrow \chi \bar\chi$ is the freeze-in mechanism because of tiny $g_d$. 
\end{itemize}
Both of these scenarios are illustrated in Fig.\,\ref{fig:F_diagrams}. 

The corresponding FI calculations for both the scenarios are well known \cite{Fradette:2014sza,Redondo:2008ec}. For scenario A, the mechanism is driven by fusion of electron and positron. For scenario B, the mechanism will be simply the decay rate of massive vector $V$ integrated over the entire thermal time history of the universe. Let us define the corresponding FI coupling constant as
\begin{eqnarray}
    A:~ \alpha_{\rm FI} \equiv \frac{e^2\varepsilon^2}{4\pi};~~B: \alpha_{\rm FI} \equiv \frac{g_d^2}{4\pi}.
\end{eqnarray}
Under the approximation of Ref.\,\cite{Fradette:2014sza}, the final abundance of DM can be written as
\begin{eqnarray}
Y_\chi + Y_{\bar \chi} =  \frac{n_\chi + n_{\bar\chi}}{s} &=& \frac{\alpha_{\rm FI}}{\pi^2} m_V^3 \int \frac{dT}{s H}K_1(m_V/T)~~~ \nonumber\\ 
 &=& \frac{\alpha_{\rm FI} M_{\rm Pl}}{m_\chi} \times 6\times 10^{-3}
\end{eqnarray}
where $s$, $H$  are the entropy density and the Hubble rate, with $M_{\rm Pl} =G_N^{-1/2}$. Now, we can compare this with the observed DM abundance, provided that the $\chi$ particles saturates the abundance
\begin{eqnarray}
    Y_\chi + Y_{\bar \chi} &=4\times 10^{-8} \times\frac{10\,\rm MeV}{m_\chi}\nonumber
    \end{eqnarray}
\begin{eqnarray}\implies \alpha_{\rm FI} \simeq 6\times 10^{-27}. 
    \label{a_FI_cosmo}
\end{eqnarray}
We expect that for $m_V$ much higher than dimuon threshold, this optimal value of coupling constant will decrease by a factor of less than 2. The result that both scenarios have similar values for $\alpha_{\rm FI}$ is a mere artifact of choosing $m_V=3m_\chi$. Note that this value of $\alpha_{\rm FI}$ being identical to the value derived in Ref \cite{pospelov2026} is not accidental at all. In the massless-fermion limit, each chiral neutrino species contributes half the rate of a Dirac electron, so the combined \(\nu_\mu\) and \(\nu_\tau\) contribution calculated in Ref \cite{pospelov2026} equal the \(e^+e^-\to V\) production rate, as long as one works in the $m_e\ll m_V$ limit. 

Keeping in mind the value of the freeze-in coupling  in Eq.\,\eqref{a_FI_cosmo} optimized to reproduce the observed cosmological abundance of DM, we will now calculate the amount of DM produced during the early PNS phase. As mentioned earlier, $n$-$p$ bremsstrahlung will be the mechanism governing the production of $V$ particles. Following Refs. \cite{Hardy:2017, Chang:2017, Rrapaj:2016, Chang:2018}, we evaluate the bremsstrahlung rate by using $n$-$p$ scattering data and the soft approximation limit. Although the soft approximation limit is strictly applied when the energy of the massive photon ($\omega$) emitted is less than any available energy scale, it can produce acceptable results in mild violation of this bound \cite{Rrapaj:2016}. However, in thermal medium, propagation of photon becomes different compared to  that in vacuum since it propagates as two separate modes- transverse and longitudinal, each having a distinct dispersion relation. In other words, response of the plasma is encoded in the in-medium photon polarization tensor- $\Pi_{\rm T}$ and $\Pi_{\rm L}$, denoting transverse and longitudinal component, respectively \cite{An:2013yfc,Redondo:2013lna,Hardy:2017,Chang:2017}. As a result, a kinetically mixed vector couples to these two modes differently and hence, they should be treated on different footings. Moreover, the transverse resonance production occurs when \(m_V^2 =\rm{Re}\, \Pi_{T,L}(\omega,k) \), evaluated for on-shell vector particle \cite{Hardy:2017, Chang:2017}. As shown in Refs.\,\cite{An:2013yfc,Chang:2018}, ignoring these distinctions can lead to incorrect production rates.

We will closely follow the notations used in \cite{Hardy:2017}. For clarity, we restate the definitions here. The four-momentum of the produced vector will be denoted by $K^\mu=(\omega,\mathbf{k})$, where $\omega$ is its energy, $k\equiv|\mathbf{k}|$, and $K^2=\omega^2-k^2=m_V^2$ for an on-shell vector. Let us denote the effective transverse mass by $m_{\rm T}^2(K)\equiv{\rm Re}\Pi_{\rm T}(K)$, the longitudinal frequency by ${\rm Re}\Pi_{\rm L}(K)\equiv(K^2/\omega^2)\omega_{\rm L}^2(K)$, the width of transverse mode by $\Gamma_{\rm T} \simeq - {\rm Im}\, \Pi_{\rm T}/\omega$ and the width of longitudinal mode by $- {\rm Im} \,\Pi_{\rm L} \equiv (K^2/\omega^2) \omega \sigma_{\rm L} $. The plasma frequency $\omega_p$ denotes characteristic energy scale of collective excitations of photon in medium. For a relativistic case, one can write\, \(\omega_p^2=\frac{4\pi\alpha_{\rm EM}\,n_e}{E_F}\) . Note that we use the relativistic and degenerate plasma expressions, Refs.\,\cite{Hardy:2017} and \cite{Braaten:1993}, for the evaluation of $\omega_p$ and $m_{\rm T}$.     
Equipped with this, the total number of DM produced in PNS condition can be derived easily (see Appendix \ref{detailed prod}). For continuum transverse mode, we have
\begin{equation}
\begin{aligned}
\frac{dN_{\rm T}}{dV\,dt}
={}&
\frac{16\alpha_{\mathrm{FI}}n_n n_p}
     {3(\pi m_N T)^{3/2}}\, \frac{m_V^4}{(m_{\rm T}^2-m_V^2)^2}
\\&\int_{m_V}^{\infty} dT_{\mathrm{CM}}\,
T_{\mathrm{CM}}^2 e^{-T_{\mathrm{CM}}/T}\,
A_{\rm T}\left(\frac{m_V}{T_{\rm CM}}\right)
\sigma_{np}^{(2)}(T_{\mathrm{CM}}).
\end{aligned}
\label{eq:transverse-production}
\end{equation}
with

\begin{align*}
A_{\rm T}(x)
=
\left[
\ln\left(
\frac{1+\sqrt{1-x^2}}{x}
\right)
-\sqrt{1-x^2}
\right].
\end{align*}
For a continuum longitudinal mode we have,
\begin{equation}
\begin{aligned}
\frac{dN_{\rm L}}{dV\,dt}
={}&
\frac{8\alpha_{\rm FI} n_n n_p}{3(\pi m_N T)^{3/2}}\,
\int_{m_V}^{\infty} dT_{\rm CM}\,
T_{\rm CM}^2\,
e^{-T_{\rm CM}/T}\,
\\ &\times B_{\rm L}\left(\frac{m_V}{T_{\rm CM}}\right)\,
\sigma_{np}^{(2)}(T_{\rm CM}),
\end{aligned}
\label{eq:longitudinal production}
\end{equation}
where
\begin{equation*}
B_{\rm L}(x)
=
\int_{x}^{1} dz\,
\frac{z}{\left(1-\frac{z^2\omega_{\rm L}^2}{m_V^2}\right)^2}
\sqrt{1-z^2}.
\end{equation*}
In the Eqs.\,\eqref{eq:transverse-production} and \eqref{eq:longitudinal production}, $n_n$ and $n_p$ denote number density of neutrons and protons, respectively, the variable $T_{\rm CM}$ denotes center of mass kinetic energy and $\sigma_{np}^{(2)}(T_{\rm CM})$ is angular-weighted cross section given by 
\begin{equation*}
 \sigma_{np}^{(2)}(T_{\rm CM})
\equiv
\int d\Omega_{\rm CM}\,
(1-\cos\theta_{\rm CM})\,
\frac{d\sigma_{np}}{d\Omega_{\rm CM}}.   
\end{equation*}
The quantity $\sigma_{np}^{(2)}(T_{\rm CM})$ can be extracted from data obtained from  NN-OnLine implementation of the Nijmegen PWA93 analysis \cite{Stoks:1993, NNOnline} as well as Ref.\,\cite{Rrapaj:2016}. 

As argued earlier, within the mass range considered for $m_V$, the particles can be produced via resonant transverse emission process. Applying small width approximation and assuming a spherically symmetric medium ({\em i.e.} $m_{\rm T}= m_{\rm T}\left(\omega, k,r\right)$), the rate of total number of DM produced can be derived (see Ref.\,\cite{Hardy:2017} for detailed derivation) as
\begin{equation}
\begin{aligned}
\frac{dN_{\rm T,res}}{dt}\simeq{}&
\int_{m_V}^\infty d\omega\,2k\,\frac{1}{e^{\omega/T}-1}
\varepsilon^2m_V^4\\ &\times \left(r^2\left|\frac{\partial m_{\rm T}^2}{\partial r}\right|^{-1} \right)_{m_{\rm T}^2(\omega,k,r)=m_V^2}.
\label{volumetric production resonance}
\end{aligned}
\end{equation}
Similarly, the volumetric rate of DM production via longitudinal resonance, can be given as (see Ref.\,\cite{Hardy:2017} for detailed derivation),
\begin{equation}
\begin{aligned}
\frac{dN_{\rm L, res}}{dV\, dt} \simeq {}& \frac{1}{4\pi}\varepsilon^2 m_V^2\, k_{\omega_{\rm L}}\omega_{\rm L} \, \frac{1}{e^{\omega_{\rm L}/T}}\\ & \times
\left| 1-
\frac{d \omega_{\rm L}^2}{d\omega^2}\Bigg |
_{\omega_{\rm L}}\right|^{-1}.
\label{long resonance}
\end{aligned}
\end{equation}
To proceed further, we have taken the numerical simulations of temperature ($T$) and baryon number density ($n_B$) of the PNS profile as presented in Refs.\,\cite{Roberts:2012zza, Sumiyoshi:2022uoj} and performed the integrals in Eqs.\,\eqref{eq:transverse-production}-\eqref{long resonance} to obtain total number of DM produced per baryon.
\begin{figure}[t]
\includegraphics[width=0.48\textwidth]{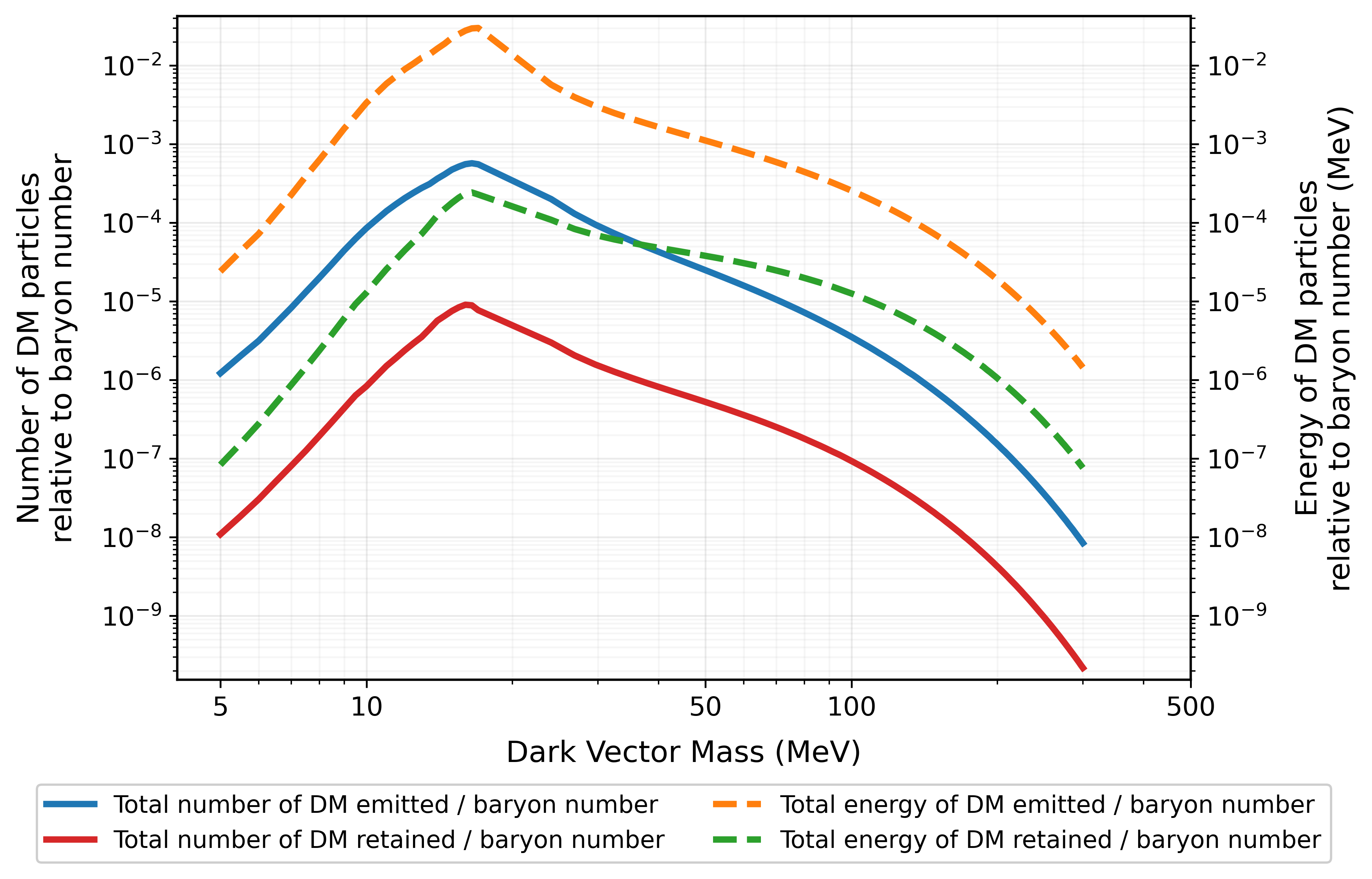}
\caption{Dark matter yield and associated energy per baryon as functions of the dark vector mass for \(m_V=3m_\chi\). Dashed blue and orange curves indicate the total production, while the solid red and dashed green curves quantify the gravitationally retained population and its energy, respectively. The freeze-in coupling is fixed by the relic abundance condition in Eq.\,\eqref{a_FI_cosmo}.}
\label{fig:prod_diagrams}
\end{figure}

However, since most of the $\chi$ and $\bar\chi$ produced are energetic enough to escape the star, the quantity of interest should be the number of DM particles retained immediately after explosion. The retention fraction depends sensitively on the ratio of $m_V/m_\chi$ \cite{pospelov2026}. For our chosen ratio of $m_V/m_\chi=3$, we have the following scenario: after the decay of boosted $V$ particles, the $\chi$ (or $\bar\chi$) emitted against the direction of the boost will be retained. Note that,with our profile, for which the escape energy varies from approximately $0.34m_\chi$ at  the center to $0.18m_\chi$ at the surface of NS, decay of $V$ particles at rest will result in escape of both $\chi$ and $\bar\chi$ from NS. Defining $\Delta \Phi(r) = \Phi_{r \to \infty} -\Phi_r$, one can easily write the probability of retention of DM particles for the mass ratio $m_V/m_\chi=3$ as (where $\gamma_V$ is the boost of parent particle $V$)
\begin{eqnarray}
\label{Pret}
    P^{ret}(\Delta \Phi,\gamma_V) = \frac12\frac{\Delta\Phi + 1 -\frac32\gamma_V +\frac{\sqrt{5}}{2}\sqrt{\gamma_V^2-1}}{\sqrt{5}\sqrt{\gamma_V^2-1}}.
\end{eqnarray}
The range for which retention probability will be non-zero is given as $\gamma_-<\gamma_V<\gamma_+$ with the following definition
\begin{equation}
    \gamma_\pm=\frac12\left(3+3\Delta\Phi \pm\sqrt{5}\sqrt{2\Delta\Phi+\Delta\Phi^2}\right).
\end{equation}
In order to find the retained number of DM particles, one needs to do the following substitution directly inside the integrals of Eqs.\,\eqref{eq:transverse-production} and \eqref{eq:longitudinal production} to incorporate retention probability factor mentioned in Eq.\,\eqref{Pret},
\begin{equation}\label{ret transverse}
A_{\rm T}\left(\frac{m_V}{T_{\rm CM}}\right) \to \int_1^{y} d\gamma_V\,
\frac{\sqrt{\gamma_V^2-1}}{\gamma_V^2}\,
P^{\rm ret}(\gamma_V,\Delta\Phi)
\end{equation}
\begin{equation}
B_{\rm L}\left(\frac{m_V}{T_{\rm CM}}\right) \to \int_1^{y} d\gamma_V\,
\frac{\sqrt{\gamma_V^2-1}}
{\left(\gamma_V^2-\omega_L^2/m_V^2\right)^2}
P^{\rm ret}(\gamma_V,\Delta\Phi)   
\end{equation}
where \(y=\min\!\left(\gamma_+,\frac{T_{\rm CM}}{m_V}\right). \)
To find out the retained number of DM particles for resonant transverse production, it is enough to simply multiply by $P_{\rm{ret}}$ factor inside the integral of Eq.\,\eqref{volumetric production resonance}. Since this factor is only a function of $r$ and $\gamma_V$, the delta function (which arises because of small width approximation and already integrated while writing Eq.\,\eqref{volumetric production resonance}) pushes it to be evaluated at the shell where resonance condition is satisfied. In other words, schematically,
\begin{equation}
\begin{aligned}
\frac{dN^\textrm{ret}_{\rm T,res}}{dt}
\simeq {}&
\int_{m_V}^\infty d\omega\,
2k\,
\frac{1}{e^{\omega/T}-1}
\varepsilon^2m_V^4 \\ &\times
\left(
r^2
\left|
\frac{\partial m_{\rm T}^2}{\partial r}
\right|^{-1} P_\textrm{ret}
\right)_{m_{\rm T}^2(\omega,k,r)=m_V^2}.
\end{aligned}
\end{equation}
After numerically determining Newtonian potential $\Delta \Phi(r)$, we proceed to evaluate all of these expressions for various $m_V$ to find out number of DM particles and stored energy per baryon. The results are shown in Fig.\,\ref{fig:prod_diagrams}. Note, we have a sharp peak at around $20\, \rm{MeV}$ indicating resonance production because at center of NS, for our profile, we have $\omega_p \sim 20\, \rm{MeV}$. It is also noteworthy to mention that for the cosmologically relevant range of $\alpha_{\rm {FI}}$ (or $\varepsilon$ equivalently), the total emission of DM cannot change energetics of SN explosion, as seen in the Fig.\,\ref{fig:prod_diagrams}. Nevertheless, for the same coupling strength, the production rate of dark photons in the resonant region of masses exceeds the $\nu\bar\nu\to V$ fusion rate, considered in our previous work \cite{pospelov2026}, by about one order of magnitude. 

After the PNS stage where DM is produced and gets bound to the newborn NS because of gravity, NS, that lives by its own rules independent of DM, begins to undergo cooling. This cooling phase is very well researched in the literature (see {\em e.g.} Refs.\,\cite{pethick,lattimer,Yakovlev2004,Potekhin2003}). The subsequent evolution of the gravitationally bound DM population depends on the relative strength of its interactions within the dark sector and with the stellar medium. In scenario A, dark-sector self-interactions can establish an internal thermal distribution characterized by a temperature $T_\chi$. Evaporation preferentially removes particles from the high-energy tail of this distribution, thereby reducing the mean energy of the retained population without substantially depleting its abundance. Consequently, the reduction in $T_\chi$ occurs more rapidly than the depletion of $N_\chi$ \cite{pospelov2026}. For scenario B, because of the smallness of $\alpha_{\rm FI}$, elastic scattering between DM particles will be inefficient. However, the retained DM population can undergo scattering with proton (or electron) long into the lifetime of the star, when its internal temperature is already small. As shown in the appendix \ref{DM cooling}, the characteristic initial cooling timescale is typically smaller than the age of the NS for the relevant benchmark couplings. Repeated scattering may reduce the orbital energy of the retained DM, leading to contraction of their orbits and increase in accumulation of DM towards the center. This is very different compared to the scenario B discussed in Ref. \cite{pospelov2026}. Therefore, in this paper, it is relatively safe to assume that effective dark matter temperature is below $\sim 0.01m_\chi$, which for the annihilation purposes is consistent with zero. It also removes ambiguity w.r.t. the distribution of dark matter as function of the radial distance from the center of the star. To good approximation, at late times, one can take $T_\chi\simeq 0$ Fermi distribution for DM particles. 


\section{Annihilation of DM}
The annihilation of the retained DM population will happen on a parametrically longer timescale compared to production timescale. This is primarily because of two reasons. Firstly, the annihilation rate will scale as $n_\chi^2$ (where $n_\chi$ is the number density of DM). Since DM population is quite dilute compared to baryon number density, the annihilation is suppressed. Secondly, as discussed earlier, the retained $\chi (\bar\chi)$ particles do not have enough energy to produce intermediate $V$ particle on-shell. Instead, the annihilation will have to proceed via an off-shell mediator and hence the entire process will be multiplied with another small coupling parameter ({\em i.e.} $\sigma_{\rm ann} \propto e^2\varepsilon^2_{\rm FI}\, g_d^2$). 

There are several possibilities regarding the mechanism of annihilation, {\em e.g.} inverse bremsstrahlung, Compton-like process, charged pion production, etc. It should be noted, since the relevant NS environment is heavily degenerate for neutron, proton and electrons, Pauli blocking will play a crucial factor in determining which processes should contribute the most.

Let us start by comparing inverse bremsstrahlung $(n+p+V^* \to n+p)$ and Compton like process $(e^-+V^* \to e^-+\gamma)$. To good accuracy, we can neglect spatial momenta of $\chi$ particles and consequently take the energy of $V^*$, Fig.\,\ref{fig:F_diagrams},  to be equal to $2m_\chi$. For the Compton like process, the relevant energy scales are- chemical potential of electron $(\mu_e)$ and energy of the $V^*$ mediator $(\omega)$. Since, $e^-$ are heavily degenerate (also ultra-relativistic), only those electrons with energy within $\sim \omega$ from the Fermi surface can participate. For the Compton like process, the rate can be written as
\begin{equation}
\begin{aligned}
    \Gamma_{eV^*}{}&\sim n_e^{\rm active}\, \sigma_{eV^*}\, v_{\rm rel}\\ &\sim \mathcal{O}(1)\,\left(\frac{\omega}{\mu_e}\right)\, n_e\, \frac{\alpha \alpha_{\rm FI}}{2 \mu_e\omega}\\ &\sim \mathcal{O}(1)\, \frac{\alpha \alpha_{\rm FI}}{2}\, \frac{n_e}{\mu_e^2}
\end{aligned} 
\end{equation}
Similarly, we can estimate the rate for the inverse bremsstrahlung process. 
\begin{equation}
    \Gamma_{npV^*} \sim \mathcal{O}(1)\, \alpha_{\rm FI}\, \left(\frac{\omega}{E_{{\rm F},n}}\right)\, \left(\frac{\omega}{E_{{\rm F},p}}\right) n_n\, \sigma_{np}\, v_{\rm F,n}
\end{equation}
In the above equation $E_{\rm F,i}$ are the Fermi energy of neutron or proton and $v_{\rm F,n}$ is the Fermi velocity of nucleons. Let us take a couple of benchmark values to compare the two rates: $n_B \simeq 0.16\, \rm fm^{-3}$, $Y_e \simeq Y_p \simeq 0.05$, $\mu_e \sim 150\, \rm MeV$, $E_{{\rm F},n} \sim 70 \, \rm MeV$, $E_{{\rm F},p} \sim 10 \, \rm MeV$, $\sigma_{np} \sim 20\, \rm mb$ and $v_{F,n} \sim 0.3$ and $\omega \simeq 2m_\chi \sim 40\, \rm MeV$. With these values, we obtain as an estimate,
\begin{equation}
    \frac{\Gamma_{npV^*}}{\Gamma_{eV^*}} \sim \mathcal{O}\left( 10^{3}\right)
\end{equation}
This implies that the Compton-like processes will be negligible compared to the inverse nuclear bremsstrahlung. The reason behind this is primarily because of high value of $\sigma_{np}$ due to strong interaction and more importantly, Pauli blocking. Compton like processes suffer heavily because only a small fraction of electron from the Fermi sea can take part. Therefore, we can safely discard Compton like processes from further consideration. Annihilation via pion, on the other hand, cannot be neglected and must be added to the inverse bremsstrahlung if it is kinematically open. In the rest of this section, we evaluate both channels,  the inverse bremsstrahlung and annihilation via pion production.
\subsection{Inverse Bremsstrahlung}
The process we are interested is
\begin{align*}
    \chi +\bar\chi \to V^*,\hspace{0.5 cm}V^*+n+p \to n+p
\end{align*}
Note that the intermediate particle $V^*$ is off-shell. For the above mentioned process, we can write DM current as ($p_1$ and $p_2$ are the four momentum associated with incoming $\chi$ and  $\bar\chi$, respectively),
\begin{equation}
    J^\chi_\nu = g_d\, \bar v(p_2)\, \gamma_\nu\, u(p_1)
\end{equation}
For off-shell mediator $V^*$, we have
\begin{equation}
    D_{\mu\nu} (q) = \frac{-i}{q^2-m_V^2}\left(g_{\mu\nu}-\frac{q_\mu q_\nu}{m_V^2}\right)
\end{equation}
where, $q^\mu= (p_1+p_2)^\mu$. Since both $\chi$ and $\bar\chi$ have same mass, we know that $q^\nu J_{\nu}^\chi=0$. To good accuracy, one can assume that hadronic current associated with the process can be factorized as
\begin{equation}
J_h^\mu \simeq \mathcal{M}_{ np}\, L_h^\mu,
\end{equation}
 where $L_h^\mu$ is the corresponding proton dipole current,
\begin{equation}
    L_h^\mu= e\varepsilon\, \left(\frac{k_1^\mu}{k_1\cdot q}-\frac{k_3^\mu}{k_3\cdot q}\right).
\end{equation}
Now, assuming $q^\mu =(2m_\chi, \mathbf{0})$ and taking the nucleons to be non-relativistic, we can write the following expression for the whole process:
\begin{equation}
    \left|\mathcal{M}\right|^2= 32\pi^2\, \frac{\alpha_{\rm FI}\alpha_d}{\left(4m_\chi^2-m_V^2\right)^2} \frac{\left|\mathbf{k_1}-\mathbf{k_3}\right|^2}{m_N^2}\, \left|\mathcal{M}\right|^2_{np},
\end{equation}
where $\mathbf{k_1}$ and $\mathbf{k_3}$ are the spatial momenta of the initial and the final state proton. 

Here, $\mathcal{M}_{{np}}$ is the scattering amplitude for the underlying $n$-$p$ collision and can be approximately traded with the elastic differential cross section by using,
\begin{equation}
\left|\mathcal{M}_{np}\right|^2= 64\pi^2 s \frac{d\sigma_{np}}{d\Omega_{\rm CM}} 
\end{equation}

Now, the energy deposited per unit time per unit volume, caused by annihilation of DM pairs, can be written as
\begin{align}
\frac{dE^{\rm inv}_{\rm ann}}{dVdt} = 2m_{\chi}
\int \frac{d^{3}{p}_{1}}
{(2\pi)^{3}2E_{\chi}}f_{\chi}
\int \frac{d^{3}{p}_{2}}
{(2\pi)^{3}2E_{\bar\chi}}f_{\bar{\chi}}\nonumber\\
\int \frac{d^{3}{k}_{1}}
{(2\pi)^{3}2E_{1}}
f_{p}(E_{1})
\int \frac{d^{3}{k}_{2}}
{(2\pi)^{3}2E_{2}}
f_{n}(E_{2}) \nonumber\\
\int \frac{d^{3}{k}_{3}}
{(2\pi)^{3}2E_{3}}
\bigl[1-f_{p}(E_{3})\bigr]
\int \frac{d^{3}{k}_{4}}
{(2\pi)^{3}2E_{4}}
\bigl[1-f_{n}(E_{4})\bigr] \nonumber\\\times
(2\pi)^{4}
\delta^{(4)}
\left(
k_{1}+k_{2}+q-k_{3}-k_{4}
\right)|\mathcal{M}|^{2}.
\label{inv brem annihilation}
\end{align}
In the Eq.\,\eqref{inv brem annihilation}, $f_i$ is the distribution function of $\rm i^{th}$ species. Note the presence of $\bigl[1-f_{i}(E_{j})\bigr]$ for neutron and protons, which accounts for Pauli blocking. For our scenario, we can safely take the 3 momenta of the DM particles negligible, and hence,
\begin{equation}
  \int \frac{d^{3}{p}_{1}}
{(2\pi)^{3}2E_{\chi}}f_{\chi}
\int \frac{d^{3}{p}_{2}}
{(2\pi)^{3}2E_{\bar\chi}}f_{\bar{\chi}}= \frac{n_\chi n_{\bar\chi}}{\left(4m_\chi\right)^2}  
\end{equation}
where $n_{\chi(\bar\chi)}$ is the number density of $\chi (\bar\chi)$. Also, for all practical purposes, one can safely assume the zero temperature case for the nucleons, as their temperature is completely negligible compared to the injected one, which is $2m_\chi$. This greatly simplifies the calculation. In other words, we can now write,
\begin{equation}
    f_p (E_i)= \Theta \left(E_F^p-E_i\right),\hspace{0.5 cm}f_n (E_j)= \Theta \left(E_F^n-E_j\right)
\end{equation}
where $E_F^{p(n)}$ is the Fermi energy of proton (neutron) and $\Theta$ are Heaviside theta functions.

With these notations and assumptions in mind, we can proceed in evaluating Eq.\,\eqref{inv brem annihilation} by integrating $k_4$ and obtain
\begin{align}
\frac{dE^{\rm inv}_{\rm ann}}{dVdt} ={}& 2m_{\chi}\frac{n_\chi n_{\bar\chi}}{\left(4m_\chi\right)^2}
\int \frac{d^{3}{k}_{1}}
{(2\pi)^{3}2E_{1}}
\Theta \left(E_F^p-E_1\right) \nonumber\\&
\int \frac{d^{3}{k}_{2}}
{(2\pi)^{3}2E_{2}}
\Theta \left(E_F^n-E_2\right)
\int \frac{d^{3}{k}_{3}}
{(2\pi)^{2}4E_{3}E_4}|\mathcal{M}|^{2}\nonumber\\&
\bigl[1-\Theta \left(E_F^p-E_3\right)\bigr]
\bigl[1-\Theta \left(E_F^n-E_4\right)\bigr]\nonumber\\&\times 
\delta
\left(
E_{1}+E_{2}+2m_\chi-E_{3}-E_{4}
\right).
\end{align}
Let us define the following variables,
\begin{align}
    \mathbf{P}&= \mathbf{k}_1+\mathbf{k}_2 = \mathbf{k}_3+\mathbf{k}_4;\nonumber\\ \mathbf{u}&=\frac{\mathbf{k}_1-\mathbf{k}_2}{2};\nonumber\\ \mathbf{u'}&=\frac{\mathbf{k}_3-\mathbf{k}_4}{2}
\end{align}
so that our integral becomes (keeping in mind the $2m_{\chi}\frac{n_\chi n_{\bar\chi}}{\left(4m_\chi\right)^2}$ factor in front),
\begin{align}
    I&=\int \frac{d^3P\, d^3u\, d^3u'}{(2\pi)^8 16E_1E_2E_3E_4}\, \Theta_{\rm in}\,\Theta_{\rm out}\nonumber\\&\times\delta
\left(E_{1}+E_{2}+2m_\chi-E_{3}-E_{4}
\right) \left| \mathcal{M}\right|^2 ,
\label{inv brem annihilation1}
\end{align}
where $\Theta_{\rm in}= \Theta(p_F^p-p_1)\, \Theta(p_F^n-p_2)$ and \(\Theta_{\rm out}= \Theta(p_3-p_F^p)\, \Theta(p_4-p_F^n)\). We also take the energy delta function in a more convenient form,
\begin{align}
 \delta
\left(E_{1}+E_{2}+2m_\chi-E_{3}-E_{4}\right) &= \delta \left(2m_\chi+\frac{u^2-u'^2}{m_N}\right) \nonumber\\ &= \frac{m_N}{2u_*}\,\delta\left(u'-u'_*\right). 
\label{delta integral}
\end{align}
In the above expression, $u'_*= \sqrt{u^2+4m_Nm_\chi}$. Substituting Eq.\,\eqref{delta integral} into Eq.\,\eqref{inv brem annihilation1}, and integrating $u'$ variable, we arrive at
\begin{align}
    I=\int \frac{d^3P\,d^3u}{(2\pi)^8}\, \frac{m_N u_*}{32}\, \int d\Omega_{u'} \frac{\Theta_{\rm in}\Theta_{\rm out}}{E_1E_2E_3E_4} \left|\mathcal{M}\right|^2\bigg|_{u'=u'_*}.
\end{align}
\begin{figure}[t]
\includegraphics[width=0.48\textwidth]{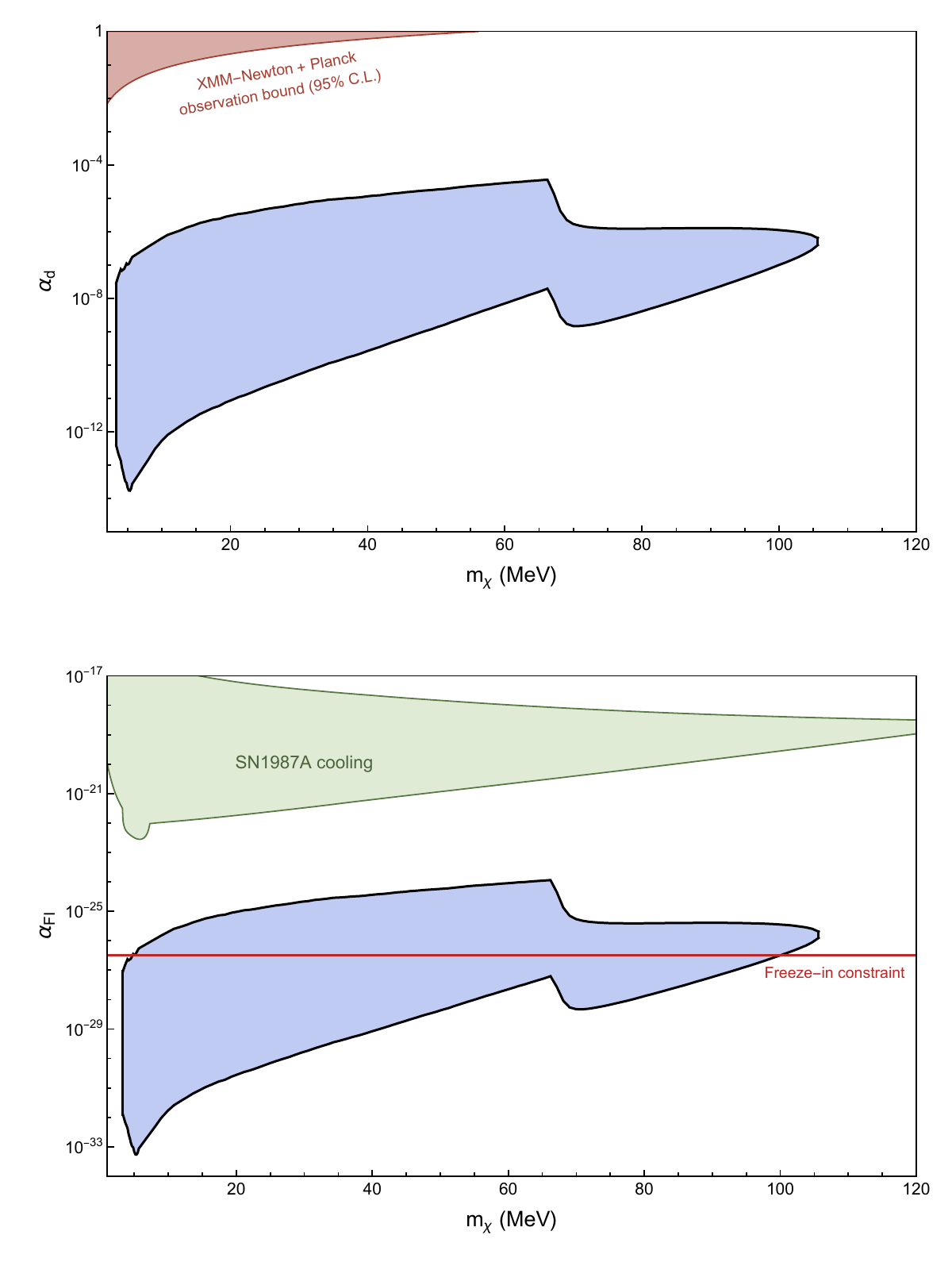}
\caption{NS heating constraints as exclusion plots in DM parameter space for scenario A. Considering $m_V/m_\chi=3$, the blue region is excluded by this work. Top panel: NS heating constraints on $\{m_\chi,\alpha_d\}$ parameter space when $\alpha_{\rm FI}$ is set to reproduce cosmological abundance of DM. The red region denotes the excluded region obtained from XMM-Newton X-ray and Planck Sunyaev-Zeldovich observation. Bottom panel: $\alpha_d$ is fixed at $10^{-7}$, and constraints are shown on $\{m_\chi,\alpha_{\rm FI}\}$ plane. The red solid line represents the value of $\alpha_{\rm FI}$ consistent with $\chi$ saturating DM abundance. The green shaded region represents the conventional SN1987A cooling constraint adopted from \cite{Hardy:2017}.}
\label{fig:scenarioA}
\end{figure}
The rest of the integral is performed by us numerically using Monte Carlo routines.

\subsection{Pion Production}
The DM pairs can annihilate via producing a charged pion. The process of interest is
\begin{align*}
    \chi +\bar\chi \to V^*,\hspace{0.5 cm}V^*+n \to p+\pi^-,
\end{align*}
and from the nucleon physics point of view this is similar to the pion photoproduction. 
Production of negatively charged pions is the reverse process to $\pi^-$ capture, considered recently in the context of dark sector physics in Ref.\,\cite{Chen:2019ivz}. Notice that due to the difference of the Fermi energies for neutrons and protons, the threshold for the reaction is shifted toward smaller $m_\chi$. 

Adopting very similar calculations, we evaluate the capture of two nonrelativistic dark particles to be
\begin{equation}
    \overline{|\mathcal{M}|^2}_{\chi \bar\chi n \to p\pi^-}\simeq
\frac{12 g_d^2 \epsilon^2 e^2 g_A^2 m_N^2 m_\chi^2}
{f_\pi^2 (m_V^2-4m_\chi^2)^2}
\left(1-\frac{4}{3}\beta_\pi^2
+\frac{4}{3}\beta_\pi^4\right),
\end{equation}
which is calculated in the $m_{\chi,\pi}\ll m_N$ limit. 
Here $g_A\simeq 1.27$ and $f_\pi\simeq 92~{\rm MeV}$ and $\beta_\pi$ is the velocity of the outgoing pion, $\beta_\pi\simeq \sqrt{1-\frac{m_\pi^2}{4m_\chi^2}}$.

Although the nucleons are non-relativistic, their Fermi momentum will be relevant for final phase space availability. In zero temperature, the corresponding statistical factors will be, 
\begin{equation}
    f_n(k_n)=\Theta(p_{F,n}-k_n),
    \qquad
    1-f_p(k_p)=\Theta(k_p-p_{F,p}),
    \label{eq:pion_fermi_factors}
\end{equation}
where $p_{F,n}$ and $p_{F,p}$ denote the neutron and
proton Fermi momenta, respectively. We assume a
conventional nucleonic NS interior without a pion
condensate. At the low temperature of old NS, the thermal pion population is negligible and hence the
final-state Bose enhancement factor can be approximated
as $1+f_{\pi^-}\simeq 1$. On the other hand, the shift of the threshold depends in a significant way on the assumptions about the nuclear physics involved, including in-medium shifts of the nucleon and pion masses. We treat these effects in the most simplistic way here, simply assuming non-interacting Fermi seas of free neutrons and protons. Still, these subtleties are capable of introducing at most a factor of $\sim 2 $ variation in the overall annihilation rate.  \\

With these considerations, one can write the annihilation rate as,
\begin{align}
    \frac{dN_{\rm ann}^{\pi}}{dVdt}
    ={}&
    \frac{n_\chi n_{\bar{\chi}}}{4m_\chi^2}
    \int\frac{2d^3k_n}{(2\pi)^3\,2E_n}
    \Theta(p_{F,n}-k_n)
    \nonumber\\
    &\times
    \int d\Phi_2\,
    \overline{|\mathcal{M}_{\pi}|^2}
    \Theta(k_p-p_{F,p}),
    \label{eq:pion_rate_general}
\end{align}
where $d\Phi_2$ is two body final state phase space element,
\begin{align}
    d\Phi_2={}&
    \frac{d^3k_p}{(2\pi)^3\,2E_p}
    \frac{d^3k_\pi}{(2\pi)^3\,2E_\pi}
    \nonumber\\
    &\times(2\pi)^4
    \delta^{(4)}(q+k_n-k_p-k_\pi).
\end{align}
The factor of 2 in front accounts for spin degeneracy. 

For a neutron carrying momentum $\mathbf{k}_n$, in NR limit, one can write,
\begin{equation}
    s\simeq(m_N+2m_\chi)^2
    +\frac{2m_\chi k_n^2}{m_N}.
    \label{eq:pion_s_NR}
\end{equation}
The minimum DM mass for which the process is kinematically allowed is obtained by setting $k_n=p_{F,n}$ and that results in the following,
\begin{equation}
\begin{aligned}
    m_\chi^{\rm th}\simeq \frac{1}{2}
    \Bigg[
    &\sqrt{\left(m_N+\frac{p_{F,n}^2}{2m_N}\right)^2
    +2m_Nm_\pi+m_\pi^2}
    \\
    &-\left(m_N+\frac{p_{F,n}^2}{2m_N}\right)
    \Bigg].
\end{aligned}
\end{equation}
For a representative neutron Fermi momentum of $400~\mathrm{MeV}$, the kinematic threshold is then reduced to approximately $m_\chi \sim 65\, \mathrm{MeV}$. \\

Now, Pauli blocking condition should be imposed in the rest frame of NS medium. In that frame, we have, for energy of the outgoing proton,
\begin{equation}
    E_p=\gamma_{\rm CM}
    \left(E_p^*+\beta_{\rm CM}p_*\cos\theta_*\right),
    \label{eq:pion_proton_boost}
\end{equation}
where $E_p^*$ is the energy of proton in CM frame, $p_*$ is momentum of proton in CM frame, $\theta_*$ is the angle between the outgoing proton momentum in the CM frame and the initial neutron momentum, and with $E_n$ denoting energy of the incoming neutron in NS rest frame, we have
\begin{equation}
    \beta_{\rm CM}=\frac{k_n}{2m_\chi+E_n},
    \qquad
    \gamma_{\rm CM}=\frac{2m_\chi+E_n}{\sqrt{s}}.
\end{equation}
Also, from energy conservation, the energy of the outgoing pion in the NS rest frame is given by,
\begin{equation}
    E_\pi\simeq 2m_\chi+\frac{k_n^2-k_p^2}{2m_N}.
\end{equation}

Pauli blocking implies the condition, $E_p-m_N > E_{F,p}$ or in terms of emission angle,
\begin{equation}
    \cos\theta_*>c_{\rm min},
\end{equation}
with
\begin{equation}
    c_{\rm min}=
    \frac{(m_N+E_{F,p})/\gamma_{\rm CM}-E_p^*}
    {\beta_{\rm CM}p_*}.
    \label{eq:pion_cmin}
\end{equation}
After performing the phase space integrals, the Eq.\, \eqref{eq:pion_rate_general} becomes,
\begin{align}
    \frac{dN_{\rm ann}^{\pi}}{dVdt}
    ={}&
    n_\chi n_{\bar{\chi}}
    \frac{
    3g_d^2e^2\epsilon^2g_A^2m_N^2
    }{
    16\pi^3f_\pi^2(4m_\chi^2-m_V^2)^2
    }
    \nonumber\\
    &\times
    \int_0^{p_{F,n}}dk_n\,
    \frac{k_n^2}{E_n}
    \frac{\lambda^{1/2}(s,m_N^2,m_\pi^2)}{s}
    \nonumber\\
    &\times\mathcal{A}(k_n)
    \Theta\left[s-(m_N+m_\pi)^2\right].
    \label{eq:pion_rate_final}
\end{align}
where, $\lambda(a,b,c)=a^2+b^2+c^2-2ab-2bc-2ca$
is the K\"all\'en function and the angular acceptance factor is given by
\begin{equation}
\begin{aligned}
    \mathcal{A}(k_n)
    &\equiv\frac{1}{2}
    \int_{-1}^{1} d \cos\theta_*\,\Theta(\cos\theta_*-c_{\min})
    \\
    &\quad\times
    \left(1-\frac{4}{3}\beta_\pi^2
    +\frac{4}{3}\beta_\pi^4\right),
\end{aligned}
\end{equation}

Therefore, assuming efficient deposition of the energy injected
by the annihilating DM pair, the energy deposited per unit volume per unit time will be,
\begin{equation}\label{pion annihilation}
   \frac{dE^\pi_{\rm ann}}{dV\,dt} = 2m_\chi \frac{dN^\pi_{\rm ann}}{dV\,dt} 
\end{equation}

\section{Constraint on DM}
\begin{figure}[b]
\includegraphics[width=0.48\textwidth]{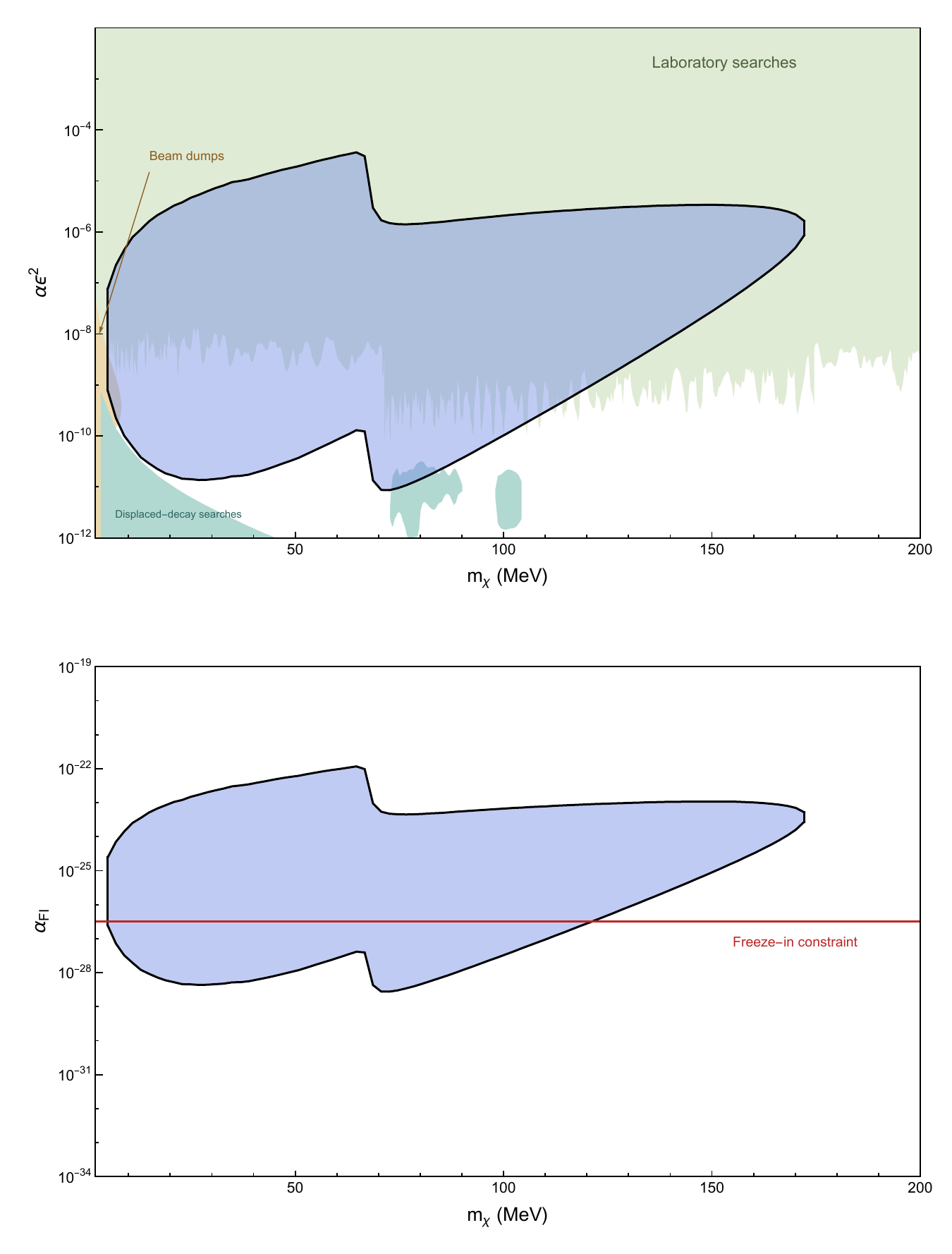}
\caption{NS heating constraints as exclusion plots in DM parameter space for scenario B. Considering $m_V/m_\chi=3$, the blue region is excluded by this work. Top panel: NS heating constraints on $\{m_\chi,\alpha\varepsilon^2\}$ parameter space when $\alpha_{\rm FI}$ is set to reproduce cosmological abundance of DM. The existing experimental constraints are grouped into laboratory searches and precision measurements (light green), beam-dump experiments (orange), displaced decay searches (dark green) compiled from  \texttt{DarkCast} database \cite{Ilten:2018crw,Baruch:2022DarkCast,DarkCastData, Lees:2014xha, Batley:2015lha, Aaij:2019bvg, Andreas:2012mt, Tsai:2019mtm, Banerjee:2019hmi, Bodas:2021fsy, FASER:2023darkphoton} and supplemented by preliminary FASER results \cite{FASER:2026DP}. Bottom panel: $\alpha\varepsilon^2$ is fixed at $10^{-9}$, and constraints are shown on $\{m_\chi,\alpha_{\rm FI}\}$ plane. The red solid line represents the value of $\alpha_{\rm FI}$ consistent with $\chi$ saturating DM abundance.}
\label{fig:scenarioB}
\end{figure}
Now we are in a position to set constraints on the DM parameter space. For that, the expressions for \(\frac{dE^\pi_{\rm ann}}{dV\,dt}\) and \(\frac{dE^{\rm ann}_{\rm ann}}{dV\,dt}\) is integrated over volume to obtain the emissivity expressions. The population of trapped DM particles is self-consistently evaluated to the time that correspond to the estimated lifetime of the coldest NS. 
As already mentioned, we utilize the observational limit on abnormal heating of PSR J2144-3933 \cite{Guillot:2019ugf},
\begin{eqnarray}
    \frac{dE}{dt}(t\sim 10^{16}\,{\rm s}) \lesssim 2.3\times 10^{39}\,\rm\frac{eV}{s}.
\end{eqnarray}
Fig.\,\ref{fig:scenarioA} shows the results for scenario A.  The top panel shows that for $\alpha_d > 10^{-4}$, the annihilation happens too early to put constraint via late stage heating of NS. For comparison, in the top panel of the Fig.\,\ref{fig:scenarioA}, we have plotted the constraint obtained from XMM-Newton X-ray and Planck Sunyaev-Zeldovich observation of 12 clusters, which gives \cite{Eckert:2022}
\begin{equation}
    \frac{\sigma_{\chi\bar\chi}}{m_\chi}< 0.19\,\, \rm{cm}^2/g
\end{equation}
In our model, this observational constraint gets translated into the following limit in $\alpha_d$,
\begin{equation}\label{eq limit}
    \alpha_d < 0.39\left(\frac{m_\chi}{30 \, \rm{MeV}}\right)^{3/2}
\end{equation}
It can be seen from Fig.\,\ref{fig:scenarioA}, our excluded region lies at least $\mathcal{O}(10^{-4})$ lower than the limits obtained from Eq.\,\eqref{eq limit}.

For scenario B, we will have a different constraint on the parameter space as shown in Fig.\,\ref{fig:scenarioB}. This is because the number of DM retained per baryon will be different, and in particular the resonant production of DM is not operational here. The relevant production calculations were done in our previous work, see Ref.\,\cite{pospelov2026}, and in comparison with scenarion A they are straightforward. 

From Fig.\,\ref{fig:scenarioA} and \ref{fig:scenarioB}, it is clear that we have been able to exclude a number of cosmologically viable models which cannot be accessed otherwise. Both Fig.\,\ref{fig:scenarioA} and \ref{fig:scenarioB} show a kink around $m_\chi \sim 65\, \rm MeV$ in the exclusion contours because annihilation by pion production becomes kinematically allowed. The upper boundary shifts downwards because more efficient depletion of the DM population can happen at a lower coupling. The lower boundary also shifts downwards since the additional annihilation channel allows sufficient heating at smaller coupling.


\section{Discussion and Conclusion}
In this work, as a continuation of our previous work \cite{pospelov2026}, we have studied the production of FI DM in PNS environment for a specific vector portal model, {\em i.e.} the dark photon. The production calculation includes separate treatment of longitudinal and transverse in-medium photon modes along with the continuum and resonant production of the dark photon particle $V$. We have observed that even for the resonant production, which occurs around $m_V \sim 20 \, \rm{MeV}$, number of DM produced is $\mathcal{O}(10^{-3})$ per baryon and hence does not affect the energetics of the explosion. At the same time, in the resonant region, the dark-photon-coupled DM exhibits stronger production rate compared to the previously studied neutrino-coupled models. Still, a considerable fraction of DM particles get gravitationally bound to neutron stars and eventually become available for annihilation.

The annihilation of this DM population proceeds primarily through inverse bremsstrahlung and pion production. Since this annihilation process involves off-shell mediator, it is slow but still comparable to the age of star which enables us to apply existing NS observations to obtain constraint on DM parameter space. Ultimately, we have picked the anomalous late heating constraint from PSR J2144-3933 and obtained new constraints on DM parameter space. Although throughout this work we have used $m_V=3 m_\chi$ as the most commonly used benchmark, this ratio is not fixed from first principles and can vary. It is clear that if $m_V$ becomes parametrically large compared to $m_\chi$, it would be hard to produce because of the Boltzmann suppression and the retained   fraction of DM will also be small. We also note that small values of $m_V$, including a well-studied model with $m_V \to 0$, would require a separate investigation. In particular, when vector particles are very light, additional energy loss mechanisms are possible and application of the heating constraint may not work.

We should mention that a detailed study of the thermalization and evaporation of the retained DM may improve the constraint. We also have not taken into account the collective effects of the stellar medium in the annihilation process. Similar to the resonant production, annihilation can also be resonantly enhanced when $2m_\chi \simeq \omega_p (r)$, in the limit of negligible DM momentum. It may not strengthen the exclusion limits since earlier depletion of DM population is also possible because of this annihilation process. Moreover, $\omega_p(r)$ at a late time is sensitive to the choice of stellar model because it depends on $Y_e$. Hence, the choice of nuclear equation of state and composition plays an important role in determining the rate of annihilation via inverse bremsstrahlung method. However, owing to $\omega_p \sim 9-12 \, \rm MeV$ at the center of the star, the affected region will be mostly the low mass regime, {\em e.g.} at $m_\chi \sim \ 5-6 \, \rm MeV$. Only in that mass regime, do we expect to have an additional model-dependent curvature in the exclusion region. 

It is important to emphasize that while the heating of cold NS provides an important constraint on FI DM models, there is a considerable sensitivity to model assumptions about the conditions during the PNS stage, and late time composition and equation of state for NS. Aside of ``usual" model dependence due to imprecise knowledge of temperature profiles during the explosion phase, the dark-photon-mediated models pick additional uncertainty due to $np\to np \chi \bar\chi$ processes that are treated very approximately. Moreover, unlike the lepton-force-mediated case studied by us earlier, Ref.\,\cite{pospelov2026}, the dark-photon-mediated annihilation also brings additional uncertainties, as the annihilation itself is sensitive to hadronic physics in the high density regime. We would like to mention at this point that the upper boundaries of the exclusion regions are less sensitive to various assumptions since the late time abundance is controlled by re-annihilation. Additionally, scenario B has a much more definitive prediction for the initial abundance due to a simple decay of the thermalized $V$ particles, and in that sense the exclusion plots in that scenario have smaller uncertainties. 

As a first measure of quantifying uncertainties, one can use a different input for SM temperature, $T(r,t)$, and baryon number density, $n_B(r,t)$ and observe how this may affect the exclusion plots. For example, if we use the simulation results from the Ref.\,\cite{Sumiyoshi:2022uoj}, higher number of DM particles will be produced (because of higher temperature of the hottest phase of PNS).  This model dependency is expected, and common for the application of SN to dark sector physics,  and especially when $m_\chi/T$ is large where small variations in temperature will result in large variations of yields. In this work, we adopt the PNS simulations that lead to more conservative bounds.

To conclude, given the uniqueness of the DM probe mechanism introduced in our two works,  it would also be worthwhile to extend this idea to other types of FI DM interactions, to bosonic DM,  as well as to the electromagnetic signatures produced due to annihilation of FI DM just outside NS radius.

{\bf Acknowledgement.} The work of M.P. is supported in part by the U.S. Department of Energy under Grant No.~DE-SC0011842 at the University of Minnesota. 

\appendix
\section{Continuum production of DM}\label{detailed prod} This appendix contains additional details for the hadronic production of $\chi\bar\chi$ pairs. As mentioned earlier, we are limiting ourselves by the  soft bremsstrahlung approximation. We will assume the nucleons are non-relativistic and Pauli blocking is not a factor for the PNS environment we are considering \cite{Hardy:2017, Chang:2017, Chang:2018}.

Let us assume that the produced dark vector (which in this case is V) has four momentum $K=(\omega, \mathbf{k})$. This dark vector mixes differently with longitudinal and transverse modes of in-medium photon. Hence, the mixing parameter depends on which mode is being considered. As mentioned in \cite{Hardy:2017}, under off-resonance condition, these mixing parameters are given as
\begin{eqnarray}
    \varepsilon_{\rm T}^2= \varepsilon^2 \frac{m_\chi^4}{\left(m_{\rm T}^2-m_V^2\right)^2}\\
    \varepsilon_{\rm L}^2= \varepsilon^2 \frac{\omega^4}{\left(\omega^2-\omega_{\rm L}^2\right)^2}
\end{eqnarray}
Here, $\varepsilon_{\rm T}$ and $\varepsilon_{\rm L}$ denote mixing parameter for transverse and longitudinal mode respectively. Now, one can write the bremsstrahlung matrix element as ($S_{\rm L,T}$ is spin degeneracy factor) 
\begin{equation}
|M|^2_{\gamma np}
=
\frac{4\pi \alpha_{\rm EM}\,\varepsilon_{\rm L,T}^2}{S_{\rm L,T}}
\left(\sum_{\rm pol.}(\epsilon\!\cdot\!J)^2\right)
|M|^2_{np}
\end{equation}
where, $J^\mu$ is the dipole current (taking $p_1,\,  p_2$ as incoming four momentum for proton and neutron, respectively and $p_3,\,  p_4$ as outgoing four momentum for proton and neutron, respectively)
\begin{equation}
    J^\mu= \left(\frac{p_1^\mu}{p_1\cdot q}-\frac{p_3^\mu}{p_3\cdot q}\right)
\end{equation}
In medium, the polarization projectors are also different compared to vacuum. They are given as
\begin{eqnarray}
\begin{aligned}
\sum_{\rm\,pol.}\epsilon_\mu\epsilon_\nu{}&=
P^{\rm T}_{\mu\nu}+P^{\rm L}_{\mu\nu},\\
P^{\rm T}_{\mu\nu}
&=
(1-\delta_{\mu 0})(1-\delta_{\nu 0})
\left(\delta_{ij}-\frac{K_i K_j}{|\mathbf{k}|^2}\right),\\
P^{\rm L}_{\mu\nu}
&=
-g_{\mu\nu}
+\frac{K_\mu K_\nu}{K^2}
-P^{\rm T}_{\mu\nu}.
\end{aligned}
\end{eqnarray}
Using these expressions for polarization projectors along with the expression for $J^\mu$, we can easily write down the following expression,
\begin{eqnarray}
\begin{aligned}
    P_{\rm T}^{\mu\nu}J_\mu J_\nu
{}&=
\mathbf{J}\cdot\mathbf{J}-\frac{(\mathbf{J}\cdot\mathbf{k})^2}{\omega^2 v^2}\\ &= \left|\mathbf{J}\right|^2 \sin^2\theta
\end{aligned}
\end{eqnarray}
where $v$ is the photon velocity and $\theta$ is the angle between $\mathbf{J}$ and $\mathbf{k}$. Since the nucleons are non-relativistic, we can approximate \(p_i\!\cdot\!k\simeq m_N\omega\). Since the scattering is elastic, in CM frame we have \(|\mathbf{p_1}|=|\mathbf{p_2}|=p\). That means, the CM kinetic energy will be $T_{\rm CM}=\frac{p^2}{m_N}$. Now we are in a position to find out the angular average of the transverse projection of the dipole current which will be a useful quantity for our calculation.
\begin{eqnarray}\label{transverse pol angular}
\begin{aligned}
\int d\Omega\, (\epsilon_{\rm T} \cdot J)^2={}&\int d\Omega\, P_{\rm T}^{\mu\nu}J_\mu J_\nu\\&=
\frac{16\pi}{3}\,
\frac{T_{\rm CM}}{m_N\omega^2}\,
(1-\cos\theta_{\rm CM}).
\end{aligned}
\end{eqnarray}
Similarly, for longitudinal mode, we can write,
\begin{equation}
P_L^{\mu\nu}J_\mu J_\nu
=
-(J\!\cdot\!J)+\frac{(J\!\cdot\!K)^2}{K^2}-P_T^{\mu\nu}J_\mu J_\nu.
\end{equation}
Now, applying gauge invariance and performing the angular integral for the longitudinal projection of the dipole current, we have,
\begin{eqnarray}
    \begin{aligned}
        \int d\Omega\, (\epsilon_{\rm L}\!\cdot\!\rm L)^2{}&=\int d\Omega\, P_{\rm L}^{\mu\nu}J_\mu J_\nu\\&=
\frac{8\pi}{3}(1-v^2)\frac{T_{\rm CM}}{m_N\omega^2}(1-\cos\theta_{\rm CM})
    \end{aligned}
\end{eqnarray}
Note, we are interested in on-shell production of V and hence, \(\qty(1-v^2)=m_V^2/\omega^2\)
First, let us try to derive the expressions relevant for transverse mode with more care. For transverse mode, we have
\begin{eqnarray}
\begin{aligned}
\frac{dN_T}{dVdt}{}&=\frac{4\pi \alpha_{\rm EM}\,\varepsilon_{\rm T}^2}{S_{\rm T}}
\int \frac{d^3k}{(2\pi)^3\,2\omega}\\&\times
\int \frac{d^3p_1}{(2\pi)^3\,2E_1} f_n(E_1)
\int \frac{d^3p_2}{(2\pi)^3\,2E_2} f_p(E_2)\\&
\times
\int \frac{d^3p_3}{(2\pi)^3\,2E_3}\bigl(1-f_n(E_3)\bigr)\\&\times
\int \frac{d^3p_4}{(2\pi)^3\,2E_4}\bigl(1-f_p(E_4)\bigr)
(2\pi)^4\\&\times \delta^{(4)}(p_1+p_2-p_3-p_4-k)
(\epsilon_{\rm T}\!\cdot\!J)^2 |M_{np}|^2.
\end{aligned}
\end{eqnarray}
We will work in soft-radiation approximation. Also, for simplicity, the nucleons are assumed to be neither degenerate nor relativistic \cite{Chang:2017}.
In CM frame, we can write
\begin{equation}
\begin{aligned}
E_3=E_4{}&=m_N+\frac{T_{\rm CM}}{2}\\
T_{\rm CM}=\frac{|\mathbf{p}_3-\mathbf{p}_4|^2}{4m_N}&=E_{\rm CM}-2m_N.
\end{aligned}
\end{equation}
After rewriting $E_3$ and $E_4$ in terms of $E_{\rm CM}$ and integrating the delta function, we have, 
\begin{align}
\frac{dN_{\rm T}}{dVdt} ={}&
\frac{4\pi\,\alpha_{\rm EM}\,\varepsilon^{2}
m_N^{3/2}}
{(2\pi)^9 S_{\rm T}}
\int \frac{d^3k}{\omega}\nonumber\\&\times
\int \frac{d^3p_1}{E_1}\,f_n(E_1)
\int \frac{d^3p_2}{E_2}\,f_p(E_2)
\nonumber\\
&\times
\int d\Omega_{\rm CM}
(\epsilon_{\rm T}\cdot J)^2
\sqrt{T_{\rm CM}}\,
\frac{d\sigma}{d\Omega_{\rm CM}} .
\end{align}
For the non-degenerate nucleons, we can write a normalized Maxwell-Boltzmann distribution as
\begin{equation}
f_{n,p}(E)=\frac{n_{n,p}}{2}\left(\frac{2\pi}{m_N T}\right)^{3/2}
e^{-|\mathbf{p}|^2/(2m_N T)},
\end{equation}
where $n_{n,p}$ denotes the number density of neutron (or proton accordingly). Now, to simplify the required integral, we define,
\begin{align*}
    \mathbf{p}_\pm= {\mathbf{p}_1} \pm \mathbf{p}_2
\end{align*}
With this redefinition and after integrating $d\phi$, the integral simplifies to
\begin{eqnarray}
\begin{aligned}
\frac{dN_{\rm T}}{dVdt}
&=
\frac{4\pi^2 \alpha_{\rm EM}\epsilon^2}{2\times 4 (2\pi)^6 S_{\rm T}}
\frac{n_n n_p}{m_N^{7/2}T^3}\\&
\int d(\cos\theta_{\rm CM})\, \frac{d^3k}{\omega}\, d^3p_+\, d^3p_-\\&
e^{-(|\mathbf{p}_+|^2+|\mathbf{p}_-|^2)/(4m_N T)}
(\epsilon_T\!\cdot\!J)^2
\sqrt{T_{\rm CM}}
\frac{d\sigma_{np}}{d\cos\theta_{\rm CM}}.
\end{aligned}
\end{eqnarray}
One can easily see that the integral measures can be simplified as
\begin{eqnarray}
    \begin{aligned}
        d^3p_+\, d^3p_-{}&= 16\pi^2 |\mathbf{p}_+|^2\, |\mathbf{p}_-|^2\, dp_+\, dp_-\\ d^3k&= k^2\, d\Omega_\omega\, dk.
    \end{aligned}
\end{eqnarray}
Now, we need to use Eq.\,\eqref{transverse pol angular} to evaluate $d\Omega_\omega\, (\epsilon_{\rm T}\cdot J)^2$. The rest of the integral is quite straightforward once the following integrals are used:
\begin{eqnarray}\label{dk integral}
    \begin{aligned}
        \int dk\, \frac{k^2}{\omega^3}{}&= \int_{m_V}^{T_{\rm CM}} \frac{d\omega}{\omega^2}\, \sqrt{\omega^2-m_V^2}\\{}&= \ln\left[\frac{1+\sqrt{1-x^2}}{x}\right]-\sqrt{1-x^2},
    \end{aligned}
\end{eqnarray}
where $x=m_V/T_{\rm CM}$. Also, note that $|\mathbf{p}_-|^2 = 4 m_N T_{\rm CM}$ and 
\begin{eqnarray}
    \int d|\mathbf{p}|_+\, |\mathbf{p}|_+^2\, e^{\frac{|\mathbf{p}|_+^2}{(4m_NT)^{3/2}}}= 2\sqrt{\pi(m_NT)^3}.
\end{eqnarray}
Equipped with these expressions, after doing a bit of algebra, we will arrive at Eq.\,\eqref{eq:transverse-production}. The derivation for longitudinal mode can be done in a very similar way simply by replacing $\varepsilon_{\rm T} \to \varepsilon_{\rm L}$ and proceeding accordingly.

The integrals in Eq.\,\eqref{ret transverse} can be also understood easily. Note that we need to multiply the integral with the expression $P^{\rm ret}$. Note that, one can write, $\omega=\gamma_V\,m_V$ and hence, $k=m_V\sqrt{\gamma_V^2-1}$. That means, the integral in Eq.\,\eqref{dk integral} will look like 
\begin{eqnarray}
    \begin{aligned}
       \int dk\, \frac{k^2}{\omega^3}\, P^{\rm ret}= \int_1^{y} d\gamma_V\,
\frac{\sqrt{\gamma_V^2-1}}{\gamma_V^2}\,
P^{\rm ret}  ,
    \end{aligned}
\end{eqnarray}
with \(y=\min\!\left(\gamma_+,\frac{T_{\rm CM}}{m_V}\right). \) The derivation for the longitudinal mode can be done identically.

\section{Energy Transfer Through Scattering with Proton}\label{DM cooling}
For scenario A, the cooling of the DM fluid is achieved via self-scattering and evaporative cooling on relatively short time scales. For scenario B, the cooling of the retained DM particles occurs via the $\chi$-$e$ and $\chi$-$p$ scattering. This cooling occurs on relatively lojng time scales, and we need evaluate it here.  

Consider the DM scattering process with proton $\chi(p_\chi)+p(k)\rightarrow\chi(p'_\chi)+p(k')$, where the four momentum transfer from DM to proton is given by
\begin{equation}
    Q^\mu=p_\chi^\mu-p_\chi^{\prime\mu}
    =k^{\prime\mu}-k^\mu=(q_0,\mathbf{q}).
\end{equation}
The corresponding Mandelstam variable is 
$t=Q^2=q_0^2-q^2$, where $q=|\mathbf{q}|$. 
In the NR limit, $t\simeq-q^2$, 
and the spin-averaged squared matrix element is given by
\begin{equation}
    \overline{|\mathcal{M}|^2}
    \simeq
    \frac{16\epsilon^2 e^2 g_d^2 m_\chi^2 m_p^2}
    {m_V^4}.
    \label{eq:proton_matrix_element}
\end{equation}
In general, the scattering rate per DM particle in the 
proton medium can be written as
\begin{align}
    \Gamma_{\rm medium}
    ={}&2\int
    \frac{d^3k}{(2\pi)^3 2E_p}
    \frac{d^3k'}{(2\pi)^3 2E'_p}
    \frac{d^3p'_\chi}{(2\pi)^3 2E'_\chi}
    \nonumber\\
    &\times
    \frac{\overline{|\mathcal{M}|^2}}{2E_\chi}
    (2\pi)^4
    \delta^{(4)}(p_\chi+k-p'_\chi-k')
    \nonumber\\
    &\times f_p(E_p)[1-f_p(E'_p)],
    \label{eq:proton_medium_rate}
\end{align}
where $f_p(E_p)$ denotes the Fermi-Dirac distribution 
of protons. The factor of two accounts for the initial 
proton spin degeneracy, while the factor 
$1-f_p(E'_p)$ accounts for Pauli blocking of the 
final-state protons.

Defining the medium response function as $S_p(q_0,q)$, 
Eq.\,\eqref{eq:proton_medium_rate} can be expressed as
\begin{equation}
    \Gamma_{\rm medium}
    =
    \int\frac{d^3p'_\chi}{(2\pi)^3}S_p(q_0,q).
\end{equation}

Equivalently, the energy loss rate per DM particle is given by
\begin{equation}
    L_{\rm scatter}
    =
    -\frac{dE_\chi}{dt}
    =
    \int\frac{d^3p'_\chi}{(2\pi)^3}
    q_0 S_p(q_0,q).
    \label{eq:proton_energy_loss}
\end{equation}

Using momentum conservation, we can write
\begin{equation}
    \mathbf{k}'=\mathbf{k}+\mathbf{q},
\end{equation}
where $\mathbf{q}=\mathbf{p}_\chi-\mathbf{p}'_\chi$.
In the NR limit, the energy transferred to the proton 
is therefore
\begin{equation}
    q_0=E'_p-E_p
    =
    \frac{q^2+2kq\cos\theta}{2m_p},
\end{equation}
where $\theta$ is the angle between $\mathbf{k}$ and 
$\mathbf{q}$.
Integrating over the final-state proton 
momentum in Eq.\,\eqref{eq:proton_medium_rate} and taking 
the NR limit of the energy factors, we obtain
\begin{align}
    S_p(q_0,q)
    ={}&
    \frac{\overline{|\mathcal{M}|^2}}
    {32\pi^2m_\chi^2m_p^2}
    \int d^3k
    \nonumber\\
    &\times
    \delta\left(
    q_0-\frac{q^2+2kq\cos\theta}{2m_p}
    \right)
    \nonumber\\
    &\times f_p(E_p)[1-f_p(E_p+q_0)].
\end{align}

The energy conserving delta function fixes the angle $\theta$ as
\begin{equation}
    \cos\theta=
    \frac{m_pq_0-q^2/2}{kq}.
\end{equation}

The condition $\lvert\cos \theta\rvert \leq 1$ requires,
\begin{equation}
    k\geq k_-,
    \qquad
    k_-=
    \left|\frac{m_pq_0}{q}-\frac{q}{2}\right|.
\end{equation}

Performing the angular integration and introducing the 
proton kinetic energy $e_p=k^2/(2m_p)$, the response 
function can be written as
\begin{align}
    S_p(q_0,q)
    ={}&
    \frac{\overline{|\mathcal{M}|^2}}
    {16\pi m_\chi^2 q}
    \times
    \int_{e_-}^{\infty}de_p\,
    f_p(e_p)[1-f_p(e_p+q_0)],
\end{align}
where
\begin{equation}
    e_-=
    \frac{1}{2m_p}
    \left(\frac{m_pq_0}{q}-\frac{q}{2}\right)^2.
\end{equation}
\begin{figure}[t]
 \includegraphics[width=0.38\textwidth]{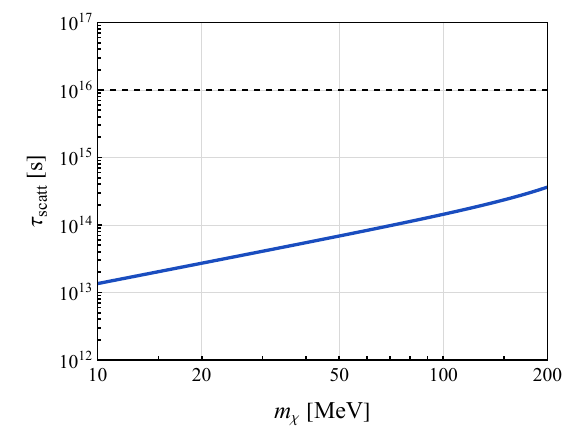}\\
 \includegraphics[width=0.38\textwidth]{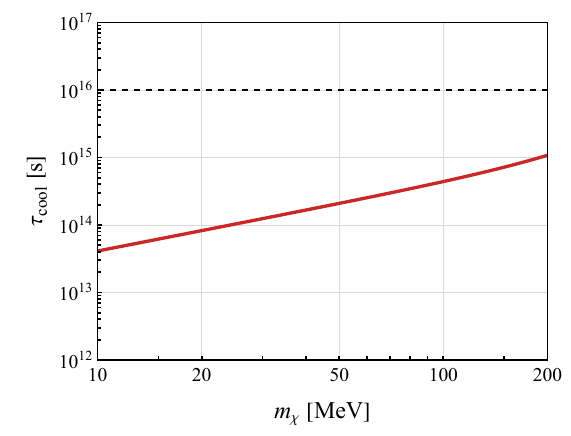}\\
 \caption{Dependence of $\tau_{\rm scatter}$ and $\tau_{\rm cool}$ on $m_\chi$ for the benchmark values $\alpha_{\rm FI} = 6 \times 10^{-27}$, $\alpha \varepsilon^2 = 10^{-9}$, $E_F = 8 \, \rm MeV$ and $(K_E)_\chi = 0.2\, m_\chi$}
 \label{fig cool profile}
 \end{figure}
Given the low temperature of the old NS under consideration, 
we approximate the proton distribution by a zero-temperature 
Fermi-Dirac distribution. Consequently, the energy integral in the response function reduces to
\begin{align}
    I_p(q_0,q)
    &\equiv
    \int_{e_-}^{\infty}de_p\,
    f_p(e_p)[1-f_p(e_p+q_0)]
    \nonumber\\
    &=
    \left[
    E_{F,p}-\max(e_-,E_{F,p}-q_0)
    \right]_+,
    \label{eq:proton_pauli_integral}
\end{align}
where $[A]_+\equiv\max(0,A)$ and $E_{F,p}$ is the fermi energy of proton.

Substituting Eq.\,\eqref{eq:proton_matrix_element} into the response function, we finally obtain
\begin{equation}
    S_p(q_0,q)
    =
    \frac{\epsilon^2 e^2 g_d^2 m_p^2}
    {\pi qm_V^4}
    I_p(q_0,q).
    \label{eq:proton_response}
\end{equation}
To evaluate $L_{\rm scatter}$ in Eq.\,\eqref{eq:proton_energy_loss}, we change the integration variable from $\mathbf{p}'_\chi$ to $\mathbf{q}$. Denoting the angle between $\mathbf{p}_\chi$ and $\mathbf{q}$ by $\psi$, 
we obtain
\begin{equation}
    q_0=
    \frac{2p_\chi q\cos\psi-q^2}{2m_\chi}.
\end{equation}

This enforces the following limits on $q_0$ and $q$,
\begin{equation}
    0\leq q\leq 2p_\chi,
    \qquad
    0\leq q_0\leq
    \frac{2p_\chi q-q^2}{2m_\chi}.
\end{equation}
Substituting Eq.\,\eqref{eq:proton_response} into
Eq.\,\eqref{eq:proton_energy_loss}, we obtain the 
energy transfer rate
\begin{align}
    L_{\rm scatter}
    ={}&
    \frac{\epsilon^2 e^2 g_d^2 m_p^2m_\chi}
    {4\pi^3m_V^4p_\chi}
    \nonumber\\
    &\times
    \int_0^{2p_\chi}dq
    \int_0^{q_0^{\rm max}}dq_0\,
    q_0 I_p(q_0,q),
    \label{eq:proton_loss_integral}
\end{align}
where $q_0^{\rm max}=(2p_\chi q-q^2)/(2m_\chi)$.
Similarly, the scattering rate per DM particle can 
be expressed as
\begin{align}
    \Gamma_{\rm medium}
    ={}&
    \frac{\epsilon^2 e^2 g_d^2 m_p^2m_\chi}
    {4\pi^3m_V^4p_\chi}
    \nonumber\\
    &\times
    \int_0^{2p_\chi}dq
    \int_0^{q_0^{\rm max}}dq_0\,
    I_p(q_0,q).
    \label{eq:proton_rate_integral}
\end{align}

We define the dimensionless ratios
\begin{equation}
    r=\frac{m_\chi}{m_p},
    \qquad
    x=\frac{p_{F,p}}{p_\chi},
\end{equation}
and the dimensionless integration variables
\begin{equation}
    y=\frac{q}{p_\chi},
    \qquad
    z=\frac{2m_\chi q_0}{p_\chi^2}.
\end{equation}
The integration domain is given by $0\leq y\leq 2$ 
and $0\leq z\leq 2y-y^2$. Then, 
Eq.\,\eqref{eq:proton_loss_integral} can be expressed as
\begin{equation}
    L_{\rm scatter}
    =
    \frac{\epsilon^2 e^2 g_d^2 m_p^2p_\chi^6}
    {32\pi^3m_\chi^2m_V^4}
    F(r,x),
    \label{eq:proton_loss_dimensionless}
\end{equation}
where the dimensionless function $F(r,x)$ is given by
\begin{align}
    F(r,x)
    ={}&
    \int_0^2dy
    \int_0^{2y-y^2}dz\,z
    \nonumber\\
    &\times
    \left\{
    \left[
    rx^2-\frac{(z-ry^2)^2}{4ry^2}
    \right]_+
    \right.
    \nonumber\\
    &\left.\qquad-
    \left[
    rx^2-\frac{(z+ry^2)^2}{4ry^2}
    \right]_+
    \right\}.
    \label{eq:proton_F_function}
\end{align}
We define the characteristic scattering timescale as
\begin{equation}
    \tau_{\rm scatt}
    =
    \frac{1}{\Gamma_{\rm medium}}.
\end{equation}
Since an individual scattering does not necessarily
transfer a substantial fraction of the DM kinetic 
energy, we additionally define the characteristic 
energy loss timescale as
\begin{equation}
    \tau_{\rm cool}
    \equiv
    \frac{E_{{\rm kin},\chi}}{L_{\rm scatter}}
    =
    \frac{p_\chi^2}{2m_\chi L_{\rm scatter}}.
\end{equation}
Using $\alpha_{\rm FI}=g_d^2/(4\pi)$ for scenario B, we obtain
\begin{equation}
    \tau_{\rm cool}
    =
    \frac{\pi m_\chi m_V^4}
    {\alpha_{\rm FI}\alpha\epsilon^2
    m_p^2p_\chi^4 F(r,x)}.
    \label{eq:proton_cooling_timescale}
\end{equation}

It is evident from Fig.\,\ref{fig cool profile} that the scattering and energy loss timescales both are smaller than the age of NS for the shown mass range. This implies that the retained DM can undergo substantial energy loss because of repeated scattering with protons, favoring their accumulation at the center of NS. Scattering of DM particles with ultra-relativistic electrons can only accelerate the cooling process.



\newpage
\bibliography{reference}
\end{document}